\documentclass[10pt,journal]{IEEEtran}
\usepackage[T1]{fontenc}
\usepackage[utf8]{inputenc}
\usepackage{amsmath,amssymb,graphicx,booktabs,url}
\usepackage{float}
\usepackage[hidelinks]{hyperref}
\hypersetup{pdftitle={Camera-Assisted Multimodal ISAC for UAV Tracking: Gains, Costs, and Calibration Tradeoffs},pdfauthor={Xingqin Lin},pdfsubject={Calibration uncertainty, exclusive-assignment reporting, and paired-mission comparison}}
\newtheorem{proposition}{Proposition}
\newtheorem{corollary}{Corollary}
\title{Camera-Assisted Multimodal ISAC for UAV Tracking: Gains, Costs, and Calibration Tradeoffs}
\author{Xingqin~Lin}
\begin{document}
\raggedbottom
\bstctlcite{IEEEexample:BSTcontrol}
\maketitle
\begin{abstract}
Camera measurements can complement radio-frequency (RF) sensing in integrated
sensing and communication for unmanned aerial vehicle tracking. Their value
depends on more than geometric accuracy: ignoring recurring misalignment can overstate
the information in repeated images, while processing delay and reporting rules
determine which estimates reach an application. This paper addresses
calibration-aware camera/RF tracking with delayed measurements. We develop
a fusion framework and analyze its local error-covariance properties.
A shared-scene Isaac Sim--Sionna pipeline connects image detections and
finite-waveform RF reception to delivered tracks, accounting for RF
acquisition and processing costs. Matched comparisons separate the effects
of detection screening, per-image uncertainty and calibration-induced
correlations across images. Camera assistance improves observed track coverage with fewer
RF acquisitions, while adding processing cost. A simpler per-image
uncertainty model retains most observed protection against misalignment.

\end{abstract}
\section{Introduction}\label{sec:introduction}
\subsection{Background and Related Research}\label{sec:related}
Integrated sensing and communication (ISAC) gives wireless infrastructure
environmental awareness through shared radio-frequency (RF)
resources~\cite{lit26_liu2022isac,lit26_zhang2021overview}.
Unmanned aerial vehicle (UAV) detection and tracking are important use cases
in Third Generation Partnership Project (3GPP) ISAC work~\cite{lin33_3gpp}.
They also illustrate the opportunity for multimodal ISAC, which combines
wireless measurements with complementary sensors~\cite{lin33_multimodal}:
wireless signals reveal range and radial motion, while cameras supply bearings.
Images can refine RF observations affected by finite bandwidth, noise and
multipath. For the wireless system, the question is how this additional
information changes the RF acquisition needed to maintain useful tracks.

Camera assistance also introduces calibration and processing tradeoffs.
Repeated images can share the same alignment error, so treating their
errors as independent can overstate accumulated information. Accounting
for that uncertainty may protect against misalignment at a cost in nominal
precision. Image processing also delays updates: an accurate estimate at
capture time need not become a useful delivered track. Reporting rules
further determine which estimates reach the application. These effects
motivate examining calibration, acquisition and delivery together, rather
than interpreting image accuracy alone as a system benefit.

Existing research addresses several parts of this problem.
Orthogonal frequency-division multiplexing (OFDM) supports radio and radar
processing~\cite{lit26_sturm2011waveform,lit26_berger2010ofdm}; waveform and
beamforming designs balance communication objectives against radar beampatterns,
estimation bounds and sidelobes~\cite{lit26_liu2018waveform,lit26_liu2022crb,lit26_keskin2025tradeoffs}.
Tracking also informs asynchronous resource allocation~\cite{lit_wu2022anchor}.

Vision-assisted wireless systems predict blockage and
handoffs~\cite{add26_charan2021vision}.
Multimodal datasets and drone measurements support communication
studies~\cite{lit_alkhateeb2023deepsense,add26_charan2025drone}; radar, camera
and positioning inputs also aid compression of vehicular channel state
information (CSI)~\cite{tvt31_srivastava2025multimodal}.
Camera-cooperative ISAC uses image and echo histories for UAV angular
tracking~\cite{lit_wu2026camera}, while vision--RF cooperation supports
vehicular beam management and clutter suppression~\cite{lit_fan2026visionrf}.

Radar--camera fusion supports detection and multi-object
tracking~\cite{lit_nabati2021centerfusion,add26_fent2025dpft,add26_cheng2026tracking};
UAV experiments demonstrate visual/radar fusion and distributed
tracking~\cite{lit_amaral2025unmodified,lit_amaral2026stations}.
Spatial and temporal calibration align modalities~\cite{add26_persic2021spatiotemporal,add26_wise2023spatiotemporal,luu2025rcautocalib};
operational radar-array self-calibration exploits targets of
opportunity~\cite{tvt31_petrov2021calibration}.
Bias filtering and correlated-estimate fusion motivate explicit systematic-error
and cross-covariance treatment~\cite{add26_friedland1969bias,add26_barshalom1986common}.

Probabilistic association resolves uncertain measurement
origins~\cite{lit_fortmann1983jpda,lit_williams2014bp}.
Motion models describe maneuvers~\cite{lit_blom1988imm,lit_costa2013mjls};
out-of-sequence updates incorporate delayed observations~\cite{lit_barshalom2002oosm,lit_garcia2021oosm}.
Consider-covariance methods propagate the effect of uncertain quantities,
such as camera alignment, into state uncertainty without estimating those
quantities online~\cite{carpenter2018navigation},
and finite-set metrics combine localization and cardinality~\cite{lit_rahmathullah2017gospa}.
Isaac Sim--Sionna co-simulation supports wireless-aware navigation and
multimodal prediction~\cite{lit_lim2026cosim,lit_yan2026simart}.
We follow the San Francisco (SFO) ISAC geometry~\cite{lit_lin2026echoes}, coupling
native image detections to finite-waveform RF outputs.

\subsection{Research Gaps and Contributions}
Independent inflation adds
calibration-induced variance to each image's measurement uncertainty but
treats that added error as independent across images. Persistent modeling
retains the dependence caused by the same alignment offset recurring in
repeated images. We ask what this dependence adds to delivered tracking,
and whether cameras reduce RF acquisitions without increasing unassigned reports.

Our main contributions are:
\begin{enumerate}
\item A calibration-aware camera/RF tracker for delayed measurements,
supported by local error-covariance analysis.
\item An Isaac Sim--Sionna simulation pipeline that connects images and
wireless measurements to delivered tracks and their processing costs.
\item A matched comparison of tracking gains, RF acquisition savings and
reporting tradeoffs across alternative calibration models.
\end{enumerate}
The rest of this paper is organized as follows.
Section~\ref{sec:system-model31} defines the system model;
Section~\ref{sec:theory31} develops the framework;
Sections~\ref{sec:simulation26} and~\ref{sec:results31} present the simulation
setup and results; Section~\ref{sec:conclusion} concludes.

\section{System Model}\label{sec:system}\label{sec:system-model31}
\begin{figure}[t]\centering
\includegraphics[width=\columnwidth]{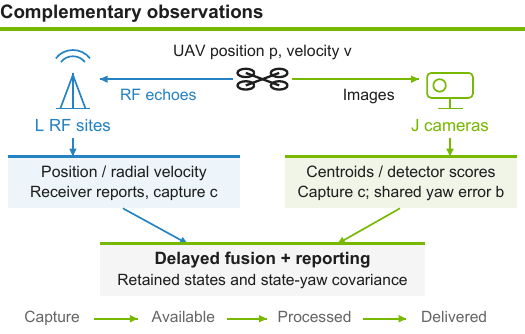}
\caption{General camera-assisted ISAC model. Complementary RF and image
measurements retain their capture times. Delayed fusion carries shared yaw
uncertainty across images; only completed, eligible tracks are delivered.}
\label{fig:system32}
\end{figure}

Figure~\ref{fig:system32} illustrates $L$ surveyed RF sites and $J$ cameras
observing UAVs in a fixed world-frame region of interest (ROI). We use
$(\cdot)^{\mathsf T}$ for transpose, $\|\cdot\|$ for Euclidean norm and
$\mathbf I_d$ for the $d\times d$ identity. Site
$\ell\in\{1,\ldots,L\}$ is at $\mathbf s_\ell\in\mathbb R^3$. UAV position
$\mathbf p\in\mathbb R^3$ and velocity $\mathbf v\in\mathbb R^3$ form the state
$\mathbf x=[\mathbf p^{\mathsf T},\mathbf v^{\mathsf T}]^{\mathsf T}\in\mathbb R^6$.
Track $i$ represents one UAV hypothesis, with existence probability $r_i$.
Only RF reports initialize tracks; images refine existing tracks.

Cruising entails small unpredictable acceleration; maneuvering allows larger
velocity changes. We represent these alternatives by $M$ motion modes. For track
$i$, component $k\in\{1,\ldots,M\}$ is a Gaussian current-state distribution under
mode $k$: a multivariate normal model whose six-entry mean estimates position
and velocity, and whose $6\times6$ covariance describes their uncertainties
and correlations. Its weight $\pi_{ik}\geq0$ satisfies $\sum_k\pi_{ik}=1$
conditional on existence. These measurement-updated weights describe
alternative beliefs about the same UAV.

Mode changes follow a continuous-time Markov chain: switching rates depend
on the current mode, rather than position or velocity. Within each mode,
unpredictable acceleration changes velocity around constant-velocity motion.
For active mode $m$ at time $t$, acceleration intensity $q_m\geq0$ sets
the strength of these velocity fluctuations:
\begin{equation}
 d\mathbf p=\mathbf v\,dt,\qquad d\mathbf v=\sqrt{q_m}\,d\mathbf W,
 \quad m\in\{1,\ldots,M\}.
 \label{eq:motion15}
\end{equation}
Here $\mathbf W\in\mathbb R^3$ is standard Brownian motion: a continuous
random process starting at zero, with independent zero-mean Gaussian
increments over disjoint time intervals. An increment over duration
$\Delta t$ has covariance $\Delta t\mathbf I_3$. This forcing is independent
of mode switching. A low-$q_m$ mode favors cruising; a high-$q_m$ mode allows
more maneuver uncertainty without prescribing a particular turn. Each
component retains current and recent capture states jointly, so late images
can correct the current track.

An RF receiver converts echoes into reports containing position, covariance
and contributing-site measurements. After fixed bias correction, the position is
$\mathbf z_{\rm p}^{\rm R}=\mathbf p+\boldsymbol\epsilon_{\rm p}$,
where the report and error are in $\mathbb R^3$, with covariance
$\mathbf R_{\rm p}=\mathbf R_{\rm packet}+\mathbf R_{\rm floor}$: reported
covariance plus a fixed uncertainty floor, all $3\times3$ matrices.
Reports derived from shared radio detections are represented once.
For RF updates, agreement between a reported position and each predicted
position determines which track it may match, how strongly each motion mode
is supported, and how the probability that the track exists changes.
Given a possible match, the state update may also use scalar radial velocities
$d_\ell=\mathbf u_\ell(\mathbf p)^{\mathsf T}\mathbf v+\epsilon_{{\rm D},\ell}$,
where $\epsilon_{{\rm D},\ell}\in\mathbb R$ is radial-velocity error and
$\mathbf u_\ell=(\mathbf p-\mathbf s_\ell)/\|\mathbf p-\mathbf s_\ell\|\in\mathbb R^3$ is
the site-to-UAV unit vector. Doppler refines the matched state but is not an
input to that scan's association, mode-weight or existence likelihoods.
Radial velocity measures motion along that
direction; sideways motion contributes little. Multipath can depart from
this direct-path approximation.

Camera $j\in\{1,\ldots,J\}$ instead measures an image location. Surveyed
rotation $\mathbf R_j^{\rm cam}\in SO(3)$ and translation $\mathbf t_j\in\mathbb R^3$ map
world to optical coordinates; $SO(3)$ contains $3\times3$ rotation matrices.
Intrinsic matrix $\mathbf K_j\in\mathbb R^{3\times3}$ and projection
$\operatorname{proj}:\mathbb R^3\to\mathbb R^2$ (division by optical depth)
predict the two-entry pixel vector
$\mathbf h_j(\mathbf p)=\operatorname{proj}[\mathbf K_j(\mathbf R_j^{\rm cam}\mathbf p+\mathbf t_j)]$.
At capture time $c$, write $\mathbf p_c=\mathbf p(c)$. The detector reports
a raw centroid $\mathbf z_j\in\mathbb R^2$: its estimated center of a UAV
candidate in native-image pixels. ``Raw'' means before
subtracting the fixed calibration bias $\boldsymbol\beta_j\in\mathbb R^2$.
The measurement also has random pixel error
$\boldsymbol\epsilon_j\sim\mathcal N(\mathbf0,\mathbf R_j)$, where $\mathcal N$ denotes a Gaussian distribution.
Here $\boldsymbol\epsilon_j\in\mathbb R^2$ and $\mathbf R_j\in\mathbb R^{2\times2}$ is its covariance in pixel$^2$.
Residual camera yaw is the vector $\mathbf b\in\mathbb R^J$ in radians,
with fixed zero-mean Gaussian prior and covariance $\mathbf B\in\mathbb R^{J\times J}$.
The $2\times J$ Jacobian $\mathbf G_j$ maps small yaw errors into pixel
displacements. Subtracting $\boldsymbol\beta_j$ once gives
\begin{equation}
 \mathbf z_j-\boldsymbol\beta_j
 =\mathbf h_j(\mathbf p_c)+\mathbf G_j\mathbf b+\boldsymbol\epsilon_j,
 \qquad\boldsymbol\epsilon_j\sim\mathcal N(\mathbf0,\mathbf R_j).
 \label{eq:camera15}
\end{equation}
Yaw rotates about world vertical at fixed camera centers. Only column $j$
of $\mathbf G_j$ is nonzero, evaluated at the predicted capture position.
The positive-semidefinite $\mathbf B$ permits shared, independent or mixed
camera errors; a shared alignment offset can therefore recur across images.

Each proposal pairs a centroid with a scalar detector score $s\in\mathbb R$.
A score of 0.9 indicates a strong response, which a building edge can also
cause; it is not a track-association probability. The fitted densities
$f_j^{\rm T}(s)$ and $f_j^{\rm C}(s)$ describe scores from UAVs and background
proposals, respectively. Background proposals occur on average $\lambda_j$
times per image. Their normalized location density $g_j(\mathbf u)$ at
$\mathbf u\in\mathbb R^2$ is higher near building edges than quiet sky if
those edges repeatedly trigger detections. Their clutter intensity is
\begin{equation}
 \kappa_j(\mathbf u,s)=\lambda_jg_j(\mathbf u)f_j^{\rm C}(s),
 \qquad\int_{\rm image}g_j(\mathbf u)\,d\mathbf u=1.
 \label{eq:clutter15}
\end{equation}
Thus $\kappa_j$ is the expected background count per unit image area and
score interval. Camera detection
probability $p_{{\rm D},j}$ is conditional on visibility, evaluated at the
predicted component mean rather than averaged over position uncertainty.

Capture time $c$ precedes detector/receiver availability; processing at time
$t$ ends with delivery. Applications query the latest completed estimate,
projected to query time. Retained capture states connect delayed images
to the current state over history duration $\tau_{\rm hist}$. A complete camera
group contains one synchronous exposure per camera. For example, an image
captured before an RF update may finish processing afterward; its original
capture time identifies which retained state it should correct.

\section{Theoretical Framework}\label{sec:theory31}
\label{sec:method15}\label{sec:method}
\subsection{Prediction and Delayed Information}
\label{sec:prediction31}\label{app:prediction24}
The tracker predicts each motion hypothesis and updates its weight as data
arrive~\cite{lit_blom1988imm,lit_costa2013mjls}. The shared drift and
diffusion matrices are $\mathbf A_{\rm cv}=[\mathbf0,\mathbf I_3;\mathbf0,\mathbf0]\in\mathbb R^{6\times6}$
and $\mathbf L_{\rm cv}=[\mathbf0;\mathbf I_3]\in\mathbb R^{6\times3}$.
These matrices advance position using velocity and inject random acceleration.
Prediction advances the current state while keeping stored capture states
at their original times. An image first corrects its capture-time state;
cross-covariances carry that correction forward to the current
track~\cite{lit_garcia2021oosm}. Images outside the retained history are skipped.

The tracker propagates the effect of a fixed yaw prior on state uncertainty,
without estimating yaw online~\cite{carpenter2018navigation}.
For a retained or current time $a$, let $\mathbf m_a\in\mathbb R^6$ be the state mean,
$\mathbf e_a=\mathbf x_a-\mathbf m_a$ the error and
$\mathbf P_{a,a'}=\operatorname{Cov}(\mathbf e_a,\mathbf e_{a'})$ the
cross covariance of errors at times $a$ and $a'$. Here
$\mathbf P_{a,a'}\in\mathbb R^{6\times6}$.
The tracker propagates $\mathbf C_a=\operatorname{Cov}(\mathbf e_a,\mathbf b)\in\mathbb R^{6\times J}$.
This retains dependence between recurring yaw error and the state errors it
has caused.
Let $\mathbf H_c\in\mathbb R^{2\times6}$ be the image-projection Jacobian with respect to the
capture state (its velocity columns are zero), and $\mathbf G_c\in\mathbb R^{2\times J}$ the yaw
Jacobian at that state. The innovation covariance $\mathbf S\in\mathbb R^{2\times2}$ and
current-state correction gain $\mathbf K_t\in\mathbb R^{6\times2}$ are
\begin{align}
 \mathbf S={}&\mathbf H_c\mathbf P_{c,c}\mathbf H_c^{\mathsf T}
 +\mathbf H_c\mathbf C_c\mathbf G_c^{\mathsf T}
 +\mathbf G_c\mathbf C_c^{\mathsf T}\mathbf H_c^{\mathsf T}\nonumber\\
 &+\mathbf G_c\mathbf B\mathbf G_c^{\mathsf T}+\mathbf R_j,\nonumber\\
 \mathbf K_t={}&(\mathbf P_{t,c}\mathbf H_c^{\mathsf T}
                 +\mathbf C_t\mathbf G_c^{\mathsf T})\mathbf S^{-1}.
 \label{eq:current-gain15}
\end{align}
A selected pixel has innovation
$\boldsymbol\nu=\mathbf z_j-\boldsymbol\beta_j-\mathbf h_j(\mathbf m_{p,c})$,
where $\mathbf m_{p,c}$ is the retained position mean. For one fixed
component and associated return, the local model gives the following result.
A symmetric matrix
$\mathbf A\succeq\mathbf0$ has nonnegative variance in every direction;
$\mathbf A\succ\mathbf0$ requires strict positivity. Superscript $+$ denotes
updated moments.

\begin{proposition}[Delayed affine fusion]\label{prop:delayed32}
Let $\mathbf e_t,\mathbf e_c,\mathbf b$ be jointly zero-mean errors with
positive-semidefinite joint covariance, and let
$\boldsymbol\nu=\mathbf H_c\mathbf e_c+\mathbf G_c\mathbf b+\boldsymbol\epsilon$.
Assume zero-mean $\boldsymbol\epsilon$ is uncorrelated with those errors,
with covariance $\mathbf R_j$, and $\mathbf S\succ\mathbf0$.
Write $\mathbf N_t=\mathbf P_{t,c}\mathbf H_c^{\mathsf T}+\mathbf C_t\mathbf G_c^{\mathsf T}$.
For a state-only affine correction $\mathbf m_t^+=\mathbf m_t+\mathbf L\boldsymbol\nu$
with gain $\mathbf L$ and error $\mathbf e_t^+=\mathbf e_t-\mathbf L\boldsymbol\nu$,
the gain $\mathbf K_t=\mathbf N_t\mathbf S^{-1}$ uniquely minimizes the
error covariance in positive-semidefinite order. Its covariance updates are
$\mathbf P_{t,t}^+=\mathbf P_{t,t}-\mathbf N_t\mathbf S^{-1}\mathbf N_t^{\mathsf T}$
and $\mathbf C_t^+=\mathbf C_t-\mathbf K_t(\mathbf H_c\mathbf C_c+\mathbf G_c\mathbf B)$.
The joint covariance of $(\mathbf e_t^+,\mathbf b)$ remains positive
semidefinite with $\mathbf B$ unchanged.
\end{proposition}
\begin{IEEEproof}[Proof sketch]
For any fixed gain $\mathbf L$, the updated error covariance $\mathbf P_t(\mathbf L)$ is
\begin{align}
 \mathbf P_t(\mathbf L)
 &=\mathbf P_{t,t}-\mathbf L\mathbf N_t^{\mathsf T}
   -\mathbf N_t\mathbf L^{\mathsf T}+\mathbf L\mathbf S\mathbf L^{\mathsf T}\nonumber\\
 &=\mathbf P_{t,t}^+
   +(\mathbf L-\mathbf K_t)\mathbf S(\mathbf L-\mathbf K_t)^{\mathsf T}.
 \label{eq:affine-min32}
\end{align}
The final term is positive semidefinite and vanishes only at
$\mathbf L=\mathbf K_t$. Taking cross covariance with $\mathbf b$ gives
$\mathbf C_t^+$. Since $(\mathbf e_t-\mathbf L\boldsymbol\nu,\mathbf b)$ is linear
in $(\mathbf e_t,\mathbf e_c,\mathbf b,\boldsymbol\epsilon)$, its covariance is
positive semidefinite with yaw block $\mathbf B$ unchanged.
\end{IEEEproof}

Proposition~\ref{prop:delayed32} explains why an old image can still help:
it reduces the sum of current-state error variances when
$\mathbf N_t\ne\mathbf0$, meaning its innovation remains correlated with
current error. The result applies to affine updates that leave yaw
unestimated. It does not require treating the old pixel as a current measurement.
All retained blocks receive corresponding updates; prediction, RF updates,
mode averaging and state retention also propagate $\mathbf C$.

\begin{proposition}[Recurring-error floor]\label{prop:floor32}
For $n\geq1$ observations
$\mathbf y_r=\boldsymbol\theta+\mathbf G\mathbf b+\boldsymbol\epsilon_r$,
let the signal $\boldsymbol\theta\in\mathbb R^d$ and Jacobian
$\mathbf G\in\mathbb R^{d\times J}$ be fixed, $\mathbf b$ have zero mean and covariance
$\mathbf B$, and zero-mean noises $\boldsymbol\epsilon_r$ have covariance
$\mathbf R$, independently across observations and of $\mathbf b$.
The error covariance of the average $\bar{\mathbf y}=n^{-1}\sum_r\mathbf y_r$
for estimating $\boldsymbol\theta$ is
\begin{equation}\begin{aligned}
 \mathbf V_n&=\mathbf G\mathbf B\mathbf G^{\mathsf T}
                 +\frac{\mathbf R}{n}\succeq\mathbf G\mathbf B\mathbf G^{\mathsf T},\\
 \mathbf V_n-\frac{\mathbf G\mathbf B\mathbf G^{\mathsf T}+\mathbf R}{n}
   &=\left(1-\frac1n\right)\mathbf G\mathbf B\mathbf G^{\mathsf T}\succeq\mathbf0.
 \label{eq:recurring-floor32}
\end{aligned}\end{equation}
\end{proposition}
\begin{IEEEproof}[Proof sketch]
The averaging error is $\mathbf G\mathbf b+n^{-1}\sum_r\boldsymbol\epsilon_r$.
Independence eliminates all cross terms in its covariance, yielding
$\mathbf G\mathbf B\mathbf G^{\mathsf T}+\mathbf R/n$; subtraction gives the second identity.
\end{IEEEproof}
\noindent\hspace*{\parindent}In Proposition~\ref{prop:floor32}, independent pixel noise averages down
while a fixed orientation error keeps shifting all images in the same way.
Independent inflation would shrink both terms as $1/n$, overstating the
information in repetition. Changing viewing geometry or adding independent
calibration information can change this fixed-geometry conclusion.

\subsection{Exclusive Association}
A scan contains RF reports or one camera view. Gating rejects incompatible
track--return pairs; an exclusive assignment uses each return and track at
most once.
For track $i$, component $k$ and return $a$, let $\boldsymbol\nu$ be the innovation
and $\gamma$ the normalized-innovation-squared (NIS) cutoff. The gated
density is
$\ell_{ika}=\mathbf1_{\boldsymbol\nu^{\mathsf T}\mathbf S^{-1}\boldsymbol\nu\leq\gamma}
\mathcal N(\boldsymbol\nu;\mathbf0,\mathbf S)f^{\rm T}(s_a)/p_G$
and $p_{ik}=p_{\rm D}p_G$ is the gated detection probability for an admitted
component. Here $p_{\rm D}$ is sensor detection probability and
$p_G=F_{\chi^2_d}(\gamma)$ is the chi-square gate probability, with $F$ a cumulative
distribution function, $\mathbf1$ an indicator and $\mathcal N$ a Gaussian
density. RF position uses $d=3$ and omits the score factor; cameras use $d=2$.
With return clutter intensity $\kappa_a$, the exclusive weights are
\begin{subequations}\label{eq:exclusive 15}
\begin{equation}
 w_{ia}=\frac{r_i\sum_k\pi_{ik}p_{ik}\ell_{ika}}{\kappa_a},
 \label{eq:association-return38}
\end{equation}
\begin{equation}
 w_{i0}=1-r_i+r_i\sum_k\pi_{ik}(1-p_{ik}).
 \label{eq:association-null38}
\end{equation}
\end{subequations}
The null weight includes absence and missed detection.
A track-subset dynamic program sums valid exclusive assignments to obtain
association marginals for soft state, mode and existence updates.
For cameras, a maximum-a-posteriori
(MAP) assignment selects confirmation pixels. Per-track likelihoods omit
shared-yaw dependence and cross-track covariances.

Within component $k$, let
$\alpha_a=\Pr(a\mid m=k,\text{existing},Z)$ for scan return set $Z$, with
$\sum_{a\geq0}\alpha_a=1$. Each hypothesis has represented moments
$(\mathbf m_a,\mathbf P_a,\mathbf C_a)$; the missed hypothesis $a=0$
retains the prior. RF branches may differ in packet covariance and
admitted Doppler information. Soft association retains their mean spread:
\begin{align}
 \bar{\mathbf m}&=\sum_{a\geq0}\alpha_a\mathbf m_a,\nonumber\\*
 \bar{\mathbf P}&=\sum_{a\geq0}\alpha_a\left[\mathbf P_a+
   (\mathbf m_a-\bar{\mathbf m})(\mathbf m_a-\bar{\mathbf m})^{\mathsf T}\right],\nonumber\\*
 \bar{\mathbf C}&=\sum_{a\geq0}\alpha_a\mathbf C_a.
 \label{eq:return-specific-soft16}
\end{align}
The last identity uses represented yaw means fixed at zero. Mode and
existence probabilities remain exclusive scan marginals.
\begin{corollary}[Association preserves valid moments]\label{cor:association32}
If every return hypothesis, including the missed one, has a positive-semidefinite
joint state--yaw covariance with common $\mathbf B$ and zero yaw mean,
\eqref{eq:return-specific-soft16} preserves these properties.
\end{corollary}
\begin{IEEEproof}[Proof sketch]
The mixture joint covariance is the weighted sum of branch covariances
plus the positive-semidefinite state-mean spread. Common zero yaw means
leave the yaw and cross blocks as in \eqref{eq:return-specific-soft16}.
\end{IEEEproof}
\noindent\hspace*{\parindent}Corollary~\ref{cor:association32} explains the mean-spread term: when two
returns suggest different locations, the mixture retains that disagreement
as uncertainty instead of reporting only their average. Linearization and
Gaussian moment matching approximate the nonlinear association problem.

\section{Simulation Setup}\label{sec:simulation26}
\label{sec:simulation-setup31}
\begin{figure*}[tp]\centering
\includegraphics[width=\textwidth,trim={0 14 0 0},clip]{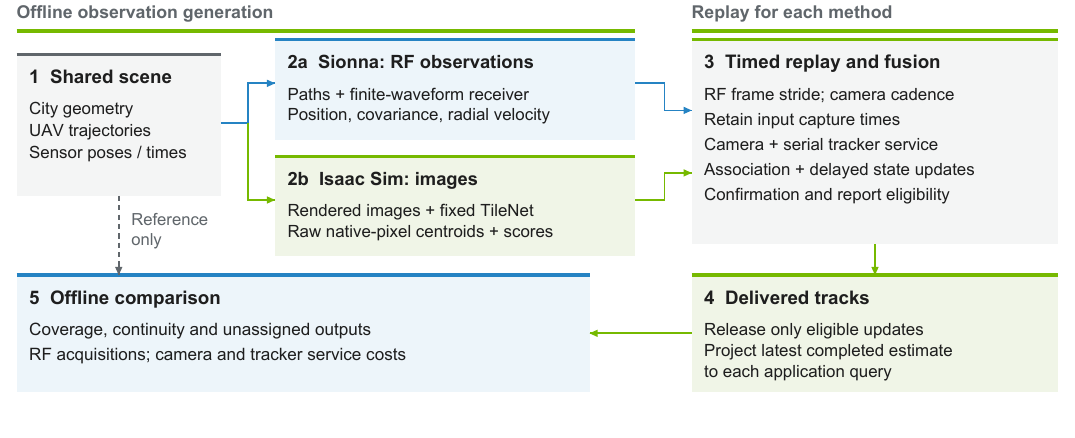}
\caption{Simulation processing sequence. Shared-scene observation generation
precedes method-specific replay. Capture times, acquisition choices and
processing availability connect measurements to delivered tracks;
reference trajectories are used only for evaluation.}
\label{fig:processing38}
\end{figure*}

Figure~\ref{fig:processing38} summarizes two simulation stages. First,
one shared mission generates camera and RF observations. Each method then
processes these saved observations using its RF acquisition stride and
measured processing-time profiles.
Availability times govern association and delayed updates; confirmation
and eligibility checks determine track delivery. Applications query
completed outputs, which are evaluated against reference trajectories.

\subsection{Sensing Scenario and Radio Resources}\label{sec:platform}
The SFO urban scenario has three surveyed transmission/reception points
(TRPs), separated by 500~m, and three cameras. This instantiates $L=J=3$
in the system model. Known positioning reference signals (PRSs) probe the
scene on an OFDM grid. Table~\ref{tab:physical_setup} summarizes the scene,
radio allocation and camera configuration.

\begin{table}[tbp]\centering\small
\caption{SFO scene and sensing parameters.}
\label{tab:physical_setup}
\begin{tabular}{@{}p{.47\columnwidth}p{.47\columnwidth}@{}}\toprule
Parameter & Value\\\midrule
Carrier / subcarrier spacing & 4~GHz / 30~kHz\\
Carrier grid bandwidth & 98.28~MHz\\
Network-union occupied PRS bandwidth & 97.92~MHz\\
Site 0/1/2 PRS bandwidth & 33.12/33.12/31.68~MHz\\
Transmit power per site & 47.229~dBm\\
Noise temperature / figure & 290~K / 5~dB\\
RF sites / separation & 3 / 500~m\\
Panel per site & $8\times8$, dual polarization\\
Acquisition frame / occasions & 32~ms / 8 when acquired\\
PRS occasion spacing & 4~ms\\
Cameras / native image & 3 / $3840\times2160$\\
Horizontal camera field of view & $45^\circ$\\
Requested exposure period & 256~ms\\
Tiles per complete group & 96 native $640\times640$ tiles\\
Surveillance radius / azimuth & 288.675~m / $30^\circ\pm60^\circ$\\
Surveillance world altitude & 25--300~m\\
PRS resource elements per network occasion & 19,584\\\bottomrule
\end{tabular}
\end{table}

\begin{figure*}[tp]\centering
\includegraphics[width=\textwidth]{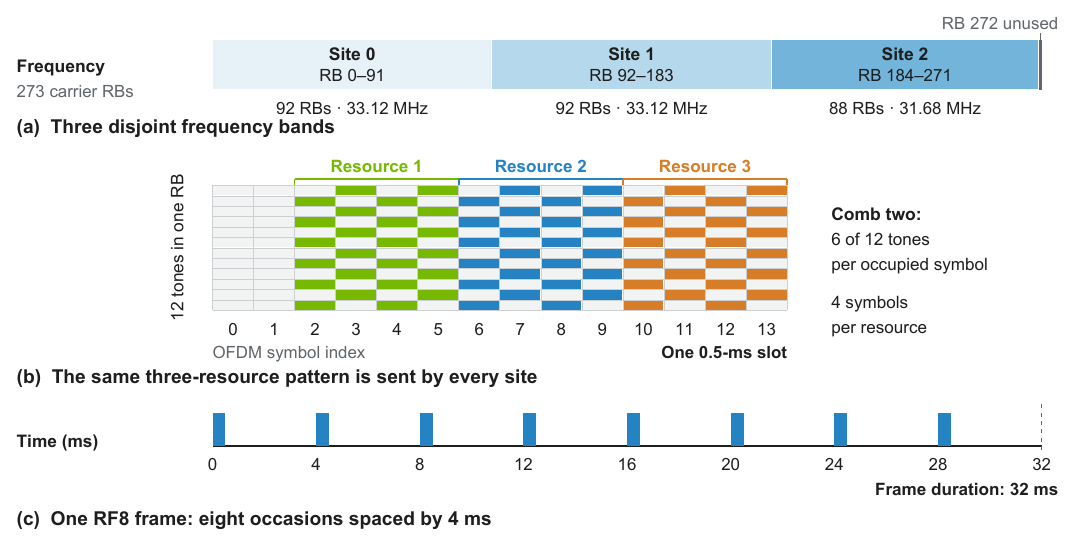}
\caption{PRS allocation in the evaluated system. Sites use separate frequency
bands. Each site transmits all three four-symbol resources in its own band,
with pilots on half the subcarriers in every occupied symbol. Eight
occasions spaced by 4~ms form one 32-ms RF8 frame.}
\label{fig:prs39}
\end{figure*}

The monostatic sites transmit and receive in disjoint frequency
bands. Each site sends three four-symbol resources per occasion,
occupying twelve symbols in its band. The PRS bandwidth and resource-element
count in Table~\ref{tab:physical_setup} aggregate the network allocation.
Figure~\ref{fig:prs39} shows the separate site bands in resource blocks
(RBs), the pilot pattern within one occasion and the eight-occasion
acquisition frame. One RB contains 12 subcarriers; a resource element is
one subcarrier during one OFDM symbol. In each site's band,
three four-symbol resources use alternating subcarriers; the network total
is therefore 19,584 resource elements per occasion.

RF8 denotes an RF acquisition frame containing eight PRS occasions over
32~ms. Scheduling selects whole frames: stride $s$ acquires every $s$th
frame. RF-only strides one, two and three form the baselines;
camera-assisted controls use stride three. We call stride-one RF
\emph{dense RF} and stride-three RF \emph{same-budget RF}. The latter uses
the same RF acquisition schedule as the camera-assisted methods; camera
processing is accounted for separately.
All three cameras capture
together every 256~ms, at the reference times of frames $0,8,16,\ldots$,
independently of the RF acquisition stride. Delivered updates can be less
frequent because processing takes time and newer work can replace a pending
request. Receiver training adds 1,280 PRS occasions per mission
to every control, separately from operational acquisitions.

\subsection{Shared-Scene Observations}
\begin{figure*}[tp]\centering
\includegraphics[width=.96\textwidth]{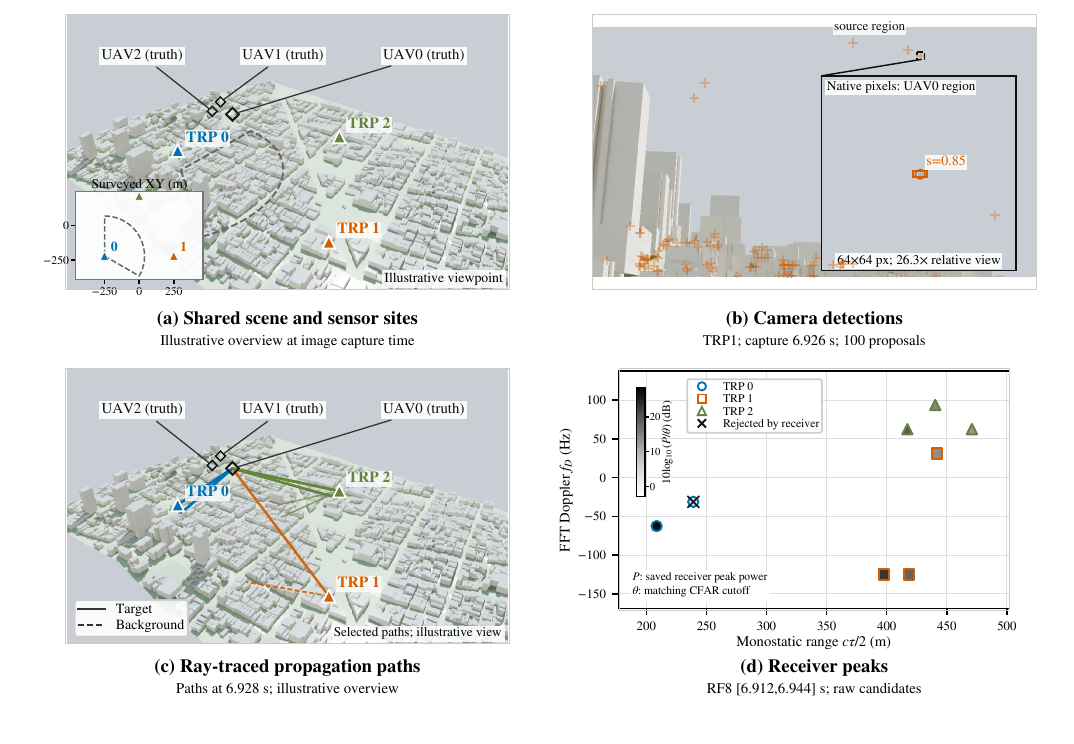}
\caption{Shared-scene example from one posthoc-selected mission.
(a) Surveyed sites and reference UAVs on an illustrative overview.
(b) Sensing-camera image, detector proposals and original-pixel inset.
(c) Selected target (solid) and background (dashed) Sionna propagation paths.
(d) Discrete receiver peaks in monostatic-range and fast Fourier transform
(FFT) Doppler coordinates.}
\label{fig:sfo-map}
\end{figure*}
Isaac Sim renders camera images, while Sionna ray tracing (RT) supplies
paths for finite-waveform RF reception~\cite{lit_nvidia2026isaac,lit_aoudia2026sionnart}.
The receiver uses constant-false-alarm-rate (CFAR) detection.
Figure~\ref{fig:sfo-map} connects one mission's native image, propagation
paths and receiver outputs.

The RF model retains complex coefficients, delays, array responses and
Doppler before waveform synthesis, including noise and cyclic-prefix (CP)
effects. Background processing, CFAR range--Doppler detection and multisite fusion produce positions,
covariances and contributing-site measurements. Position and radial
velocity derived from the same echo can have correlated errors, so their
joint update uses conservative covariance inflation. When the Doppler
consistency check fails, the update retains position alone.
The target has an
aspect-independent phenomenological radar-cross-section (RCS) law with a
$-12.81$-dBsm reference and compensated lognormal variation in a 0.3-m
cubic envelope. Its optical proxy spans $0.3\times0.3\times0.075$~m;
cameras use instantaneous, distortion-free pinhole images.

Images feed a convolutional neural network (CNN), TileNet, trained on
separate SFO images and fixed for tracking and Munich transfer. After tile
outputs are combined, the detector supplies UAV-candidate raw centroids in
native-image pixels and scalar detection scores to association and fusion.
Weights are selected by the validation F1 score, the harmonic mean of
precision and recall.
Native-image crops use a score floor of 0.1, independently of RF predictions
and without enlarging pixels. Every executed three-view group is processed
and charged, including uninformative views.

\subsection{Compared Fusion Methods}\label{sec:controls37}
We compare four camera-assisted controls. \emph{Original} assumes exact
camera alignment and uses pixel noise alone. If a UAV is predicted inside the image but no proposal fits, the missing
detection is treated as evidence against the track's existence. \emph{Screening-only} also assumes exact alignment
($\mathbf B=\mathbf0$), but ignores a camera view for a motion component
without a usable in-gate proposal ($p_{ik}=0$). If no component has one,
the view contributes no detection or missed-detection evidence to that
track. Screening therefore prevents a view without usable pixels from
reducing track confidence.

\emph{Marginal} uses the same screening and adds yaw-induced pixel variance,
$\mathbf R_j+\mathbf G_c\mathbf B\mathbf G_c^{\mathsf T}$, independently
for each image ($\mathbf C\equiv\mathbf0$). It allows for uncertain
alignment without retaining its dependence across images.
\emph{Persistent} uses \eqref{eq:current-gain15} to carry state--yaw cross
covariance $\mathbf C$, retaining the dependence caused by a recurring
alignment offset. The screened controls share association, retained history
and reporting rules. Original--Persistent changes both screening and
uncertainty treatment; Persistent--Marginal isolates the effect of
retaining persistent dependence.

\subsection{Fusion, Track Reporting and Processing Time}\label{sec:operation35}
\label{sec:witness10}\label{sec:witness25}
For each complete camera group, the tracker saves the available
capture-time estimates and processes all three views using
Section~\ref{sec:theory31}. All camera-assisted methods use the same
camera-confirmation rule before reporting a track. It triangulates
associated pixels from at least two views and requires a sufficiently
certain position consistent with the saved capture-time estimate.
The check uses pixel noise, fixed camera geometry and the saved track
uncertainty. Table~\ref{tab:witness-gates15} summarizes the checks.
Confirmation performs no additional state, association or existence update.
The Marginal and Persistent estimators still account for calibration
uncertainty when updating the track state, as described in
Section~\ref{sec:controls37}; the reporting check is common to these methods.

\begin{table}[tbp]
\centering\footnotesize\setlength{\tabcolsep}{3pt}
\caption{Camera-confirmation checks. All must pass; thresholds are engineering
choices rather than false-alert probabilities.}
\label{tab:witness-gates15}
\begin{tabular}{@{}p{.28\columnwidth}p{.66\columnwidth}@{}}\toprule
Selection & At least two MAP-selected views, each with existence-conditional
association probability $\geq.8$; retained capture prior and two RF supports.\\
Geometry & Finite, well-conditioned triangulation, including the initial
two-view fit, with positive optical depths.\\
Search region & Height $[0,400]$~m; distance from each camera $\leq1000$~m.\\
Uncertainty & Largest directional variance of position $\leq9$~m$^2$.\\
Prior agreement & Squared normalized distance from the saved capture-position
estimate $\leq16.266236$.\\
Reprojection & Squared normalized image residual $\leq9$ for two views,
or $\leq16.266236$ for three.\\
Lifetime & Expires .768~s after capture; each new complete group clears the
previous camera confirmation.\\\bottomrule
\end{tabular}
\end{table}

A reported track must have existence probability at least .8, at least two
RF support counts, measurement support no older than .512~s, and a mean
inside the ROI with modeled ROI-probability lower bound at least .95.
Thus a track whose mean is just inside the boundary can still be withheld
if much of its position uncertainty lies outside. Initializing a track
from RF supplies its first support count; an RF scan with summed association mass at least
.5 adds another. That association-mass threshold also refreshes the support
capture time for either modality. In addition, reporting requires either
camera confirmation or a stored RF report supported by at least two sites.
Camera confirmation expires .768~s after capture and is cleared at the
start of every newly accepted complete camera group, including a group
without compatible detections. RF confirmation persists, while the recency
and other reporting requirements still apply.

The two motion components use acceleration intensities
$(q_{\rm L},q_{\rm H})=(2,32)$~m$^2$\,s$^{-3}$ and initial probabilities
$(.9,.1)$. Switching rates from low to high and high to low are
$.25$ and $2$~s$^{-1}$, respectively.
Stored capture states span $\tau_{\rm hist}=2.048$~s;
the RF position covariance floor is $\mathbf I_3$~m$^2$.
Unless varied, calibration-aware controls use
$\mathbf B=\sigma_b^2\mathbf1_J\mathbf1_J^{\mathsf T}$,
$\sigma_b=0.5\pi/180$~rad, where $\mathbf1_J$ is the $J$-entry all-ones vector.
Receiver bias, measurement uncertainty, detection probability and clutter
models are fitted on development data and fixed across controls. Empty
images determine where background proposals occur and their score
distribution. On these images, camera~1 produced many background proposals,
while cameras~0 and~2 produced none; the fitted clutter model
captures this asymmetry. Prior sensitivities use fully common
$0.25^\circ/1^\circ$ priors and mixed common/independent variance.

RF capture time is the mean of the eight occasion centers; reports are
available at frame end without additional modeled receiver service.
Cameras capture synchronously every eighth frame at its reference time,
starting at frame zero; detections become available after measured group
processing. Tracker updates are serial and newer requests may replace
pending work. Separate camera and tracker service profiles determine
delivery, with every executed camera group charged, including uninformative
views. Offline generation and evaluation queries are excluded.

\subsection{Evaluation Design and Metrics}\label{sec:experiments}
We evaluate the service received by an application: accurate and continuous
tracks, the burden of unassigned outputs, and the sensing and processing
needed to obtain them.

\subsubsection{Missions and Matched Comparisons}
Table~\ref{tab:evidence08} separates development, fixed-method pilot and
descriptive transfer missions. Each occupied mission contains one to three
UAVs over 8.192~s. Six cells combine clear, partial or camera-blind
visibility with constant-velocity (CV) or harmonic-drift motion. These
categories describe surveyed sight lines, ranging from sustained
multi-camera views to no camera visibility, rather than detector success.
Equal cell weights define the benchmark; missions, not their replays, are
the replication unit.

\begin{table}[tbp]\centering\footnotesize
\caption{Simulated mission sets and their purposes. Occupied missions
are divided equally among six visibility--motion cells.}
\label{tab:evidence08}\setlength{\tabcolsep}{3pt}
\begin{tabular}{@{}lrrl@{}}\toprule
Cohort & Occupied & Empty & Purpose\\\midrule
SFO development & 48 & 16 & Development\\
SFO pilot & 18 & 6 & Fixed-method pilot\\
Munich & 12 & 4 & Descriptive transfer\\
\bottomrule\end{tabular}\end{table}

The SFO development data were used to set the yaw prior. The SFO pilot
tests the methods, prior and evaluation endpoints fixed before its new
missions were evaluated. Each method uses the same observations but its own processing
times. Nominal poses are unperturbed; common-yaw tests rotate the modeled
cameras without changing the observations.

\subsubsection{Reading the Metrics}
Table~\ref{tab:metrics41} summarizes the metrics and their complementary
roles. Coverage measures accuracy together with availability: a missing
track counts as uncovered. One-to-one matching prevents extra identities
from covering the same UAV. Queries are 32~ms apart; each mission's
coverage divides matched UAV--query opportunities by all eligible
UAV--query opportunities, then occupied missions receive equal weight.
Generalized optimal subpattern assignment (GOSPA) additionally penalizes
missed UAVs and extra reports~\cite{lit_rahmathullah2017gospa}. We use a 3-m
cutoff, order two and cardinality-penalty parameter two; tables report
root mean square (RMS) set error, while contrasts use squared mission cost.

\begin{table*}[t]\centering\footnotesize
\caption{Guide to the evaluation metrics. Coverage and set error summarize
occupied missions; $F/U$ and service totals include empty missions.}
\label{tab:metrics41}\setlength{\tabcolsep}{4pt}
\begin{tabular}{@{}p{.16\textwidth}p{.49\textwidth}p{.30\textwidth}@{}}\toprule
Metric & Meaning & What it reveals\\\midrule
$C_1$, $C_3$, $C_{30}$ & Fraction of eligible UAV--query opportunities with a track within 1, 3 or 30~m. & Fine precision, useful coverage and coarse availability.\\
Ever-served & Number of eligible mission--UAV pairs matched at least once within 3~m. & Whether a UAV is reached at all, rather than how consistently.\\
GOSPA (m) & RMS set error combining localization, missed UAVs and extra reports. & Overall quality of the reported target set.\\
ID/Frag & Total identity (ID) switches and fragmentations (Frag), using 3-m matching. A fragmentation starts a new matched run after track loss. & Identity stability and track continuity.\\
$F/U$ & Missions with an identity unassigned at its first delivered report / with any unassigned delivery, using 30-m matching. Includes post-surveillance deliveries. & How widely reporting problems are spread across missions.\\
$E_d$, $U_d$ & Unassigned query-track seconds / unassigned delivered updates per surveillance minute, for matching distance $d=3,30$~m. Concurrent identities add duration. & Duration and update burden of unassigned outputs.\\
Ellipsoid inclusion & Reference-position containment in the Gaussian 95\% three-dimensional position ellipsoid among 30-m matches with valid covariance; the all-opportunity version counts missing matches as failures. & Uncertainty containment, distinguished from availability.\\
RF/mission & Acquired PRS occasions per mission, including acquisitions whose pending processing is replaced. & Wireless sensing resource use.\\
Tracker(s), CAM(s) & Separate cohort totals of charged tracker and camera (CAM) processing service, in seconds. & Processing cost accompanying the RF saving.\\
\bottomrule\end{tabular}\end{table*}

\label{sec:metrics-resources12}
An unassigned report need not be a distant outlier: an extra nearby
identity can remain unassigned when another report already matches the
UAV. Duration and affected-mission counts therefore answer different
questions. Uncertainty containment likewise distinguishes confidence in
available estimates from tracking availability; it does not certify
reporting reliability. Service accounting follows
Section~\ref{sec:operation35}. Reported differences use unrounded mission means.

\subsubsection{Paired Comparisons}
Pairing methods on the same missions separates a method's effect from
differences in mission difficulty. We average paired differences equally
across the six cells. Let $\bar d_h$, $s_h^2$ and $n_h$ be the cell
mean, unbiased variance and number of candidate--reference mission differences,
with $n_h=8/3/2$ for development/pilot/Munich. The primary $C_3$ comparison
uses the stratified Welch construction
\begin{equation}\begin{aligned}
 \widehat\Delta&=\tfrac16\sum_{h=1}^6\bar d_h,&a_h&=\tfrac{s_h^2}{36n_h},\\
 V&=\sum_h a_h,&\nu&=\frac{V^2}{\sum_h a_h^2/(n_h-1)}.
 \end{aligned}\label{eq:paired-welch30}\end{equation}
The 95\% interval is $\widehat\Delta\pm t_{.975,\nu}\sqrt V$, where
$t_{.975,\nu}$ is the Student-$t$ quantile with $\nu$ degrees of freedom.
This approximate small-sample interval is conditional on the six fixed
cells; zero estimated standard error leaves it undefined.

Other occupied-mission endpoints and $C_3$ sensitivity use 10,000 paired
bootstrap draws within cells, with pointwise 95\% percentile intervals.
Visibility diagnostics instead weight the two motion cells within each
visibility stratum equally. The joint descriptive comparison requires a
positive lower $C_3$ bound
against same-budget and dense RF, without increases in 3-m unassigned
duration, affected missions at queries or deliveries, or the 30-m $F/U$
counts. It asks whether a coverage gain also avoids worsening reporting.

\section{Results and Discussion}\label{sec:results31}
\label{sec:simulation-results26}
\subsection{Acquisition--Tracking Tradeoff}
\label{sec:matched-resource08}
\label{sec:fresh09}
\begin{figure*}[tp]\centering
\includegraphics[width=.95\textwidth]{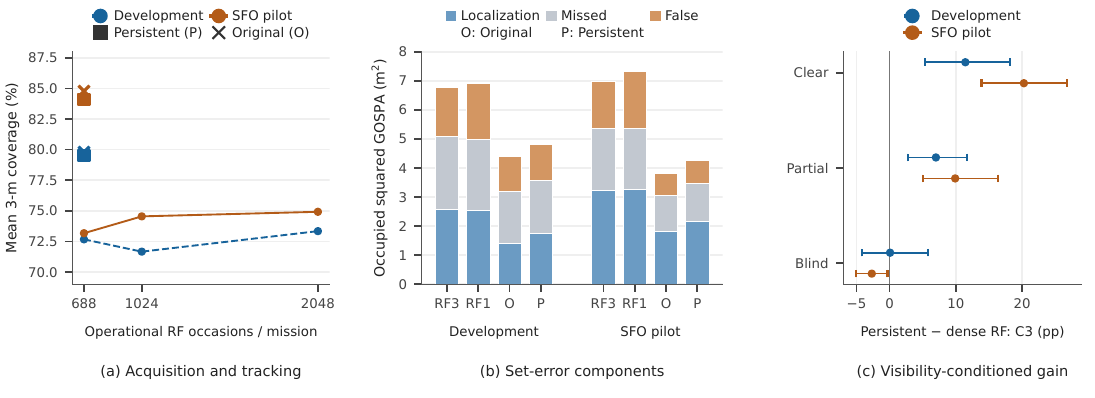}
\caption{SFO acquisition and tracking. (a) RF and camera-assisted operating
points. (b) Squared GOSPA components sum to set cost before RMS;
RF1/RF3 denote strides one/three. (c) Visibility-stratum $C_3$
differences from dense RF with pointwise paired-bootstrap intervals.}
\label{fig:resource10}
\end{figure*}

Table~\ref{tab:resource10} compares RF acquisition strides and fusion
methods in the development and pilot cohorts.
In the SFO pilot,
Persistent achieves 84.07\% 3-m coverage versus dense RF's 74.92\%, using
688 rather than 2,048 operational PRS occasions per mission.
Figure~\ref{fig:resource10}(a) places these operating points beside the
RF-only acquisition curves. Increasing RF acquisition alone produces
relatively little improvement, whereas the images provide complementary
information at the sparse RF operating point. The Persistent-minus-dense-RF
coverage differences are 6.17 and 9.16 percentage points (pp) for development
and pilot, with Welch 95\% intervals $[2.70,9.63]$ and $[4.81,13.51]$,
respectively.

\begin{table*}[t]\centering\footnotesize
\caption{Nominal SFO controls. Development/pilot coverage, GOSPA, ID/Frag and
$E_3$ use 48/18 occupied missions; $F/U$ and service use all 64/24.}
\label{tab:resource10}\setlength{\tabcolsep}{2.7pt}
\begin{tabular}{@{}llrrrrrrrrr@{}}\toprule
Cohort & Method & RF/mission & $C_1$(\%) & $C_3$(\%) & GOSPA(m) & ID/Frag & $E_3$ & $F/U$ & Tracker(s) & CAM(s)\\\midrule
Development & RF stride 3 &688&31.95&72.67&2.605&13/144&22.74&8/12&84.47&0.00\\
 & RF stride 2 &1024&32.45&71.66&2.639&20/118&26.35&11/16&131.33&0.00\\
 & RF stride 1 &2048&33.40&73.34&2.629&34/126&25.59&14/17&276.89&0.00\\
 & Original &688&55.82&79.79&2.097&12/117&16.04&10/14&146.86&534.69\\
 & Marginal &688&50.68&79.62&2.184&10/131&16.03&8/12&155.03&534.69\\
 & Persistent &688&50.57&79.50&2.194&9/130&16.52&7/12&155.06&534.69\\\midrule
SFO pilot & RF stride 3 &688&26.21&73.17&2.645&1/52&21.69&2/2&32.81&0.00\\
 & RF stride 2 &1024&27.82&74.54&2.695&7/46&25.49&4/4&52.07&0.00\\
 & RF stride 1 &2048&27.39&74.92&2.710&12/46&26.46&3/5&108.68&0.00\\
 & Original &688&56.64&84.77&1.949&0/34&9.92&2/2&56.66&199.99\\
 & Marginal &688&52.65&84.23&2.052&0/36&10.33&2/2&59.27&199.99\\
 & Persistent &688&52.76&84.07&2.067&3/38&10.72&3/3&58.96&199.99\\
\bottomrule\end{tabular}\end{table*}

Figure~\ref{fig:resource10}(b) shows how the set-error improvement is
distributed. The bars add localization, missed-UAV and extra-report costs
before taking the square root. Persistent reduces all three components
relative to dense RF in the pilot; its RMS GOSPA is 2.067~m versus
2.710~m in Table~\ref{tab:resource10}. Set quality therefore improves
along with coverage. Original
has still lower nominal set error, illustrating the precision cost of
accounting for calibration uncertainty.

Observed gains vary across the visibility groups. In Fig.~\ref{fig:resource10}(c),
the pilot's clear-view gain over dense RF is 20.26 percentage points,
whereas the camera-blind difference is $-2.68$ points. The average gain
therefore hides a contrast between visually supported and camera-blind missions.
Better coverage also need not imply better identity continuity:
Table~\ref{tab:resource10} records three pilot identity switches for
Persistent and none for Original.

\subsection{Coverage under Calibration Error}
\label{sec:matched-calibration08}

\begin{figure}[tbp]\centering
\includegraphics[width=\columnwidth]{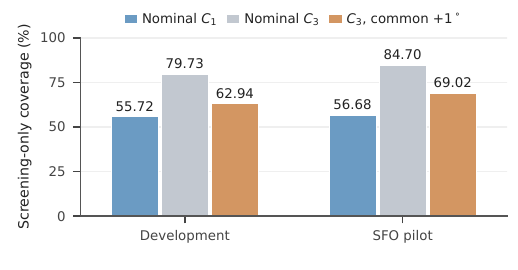}
\caption{Screening-only coverage. Grouped bars compare nominal $C_1$,
nominal $C_3$ and $C_3$ under common $+1^\circ$ yaw error.}
\label{fig:screening43}
\end{figure}

\begin{figure*}[tp]\centering
\includegraphics[width=.94\textwidth]{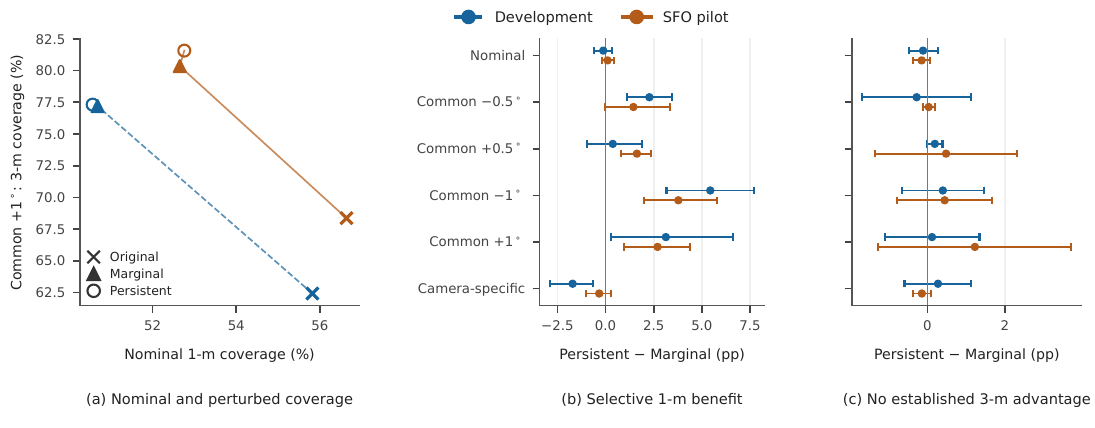}
\caption{Calibration tradeoffs in separate development and SFO pilot cohorts.
(a) Nominal $C_1$ versus $C_3$ under common $+1^\circ$ yaw error.
(b,c) Persistent-minus-Marginal differences in $C_1/C_3$ (percentage points).
Intervals use the paired mission bootstrap for $C_1$ and stratified Welch
construction for $C_3$.}
\label{fig:calibration10}
\end{figure*}

Figure~\ref{fig:screening43} separates screening from calibration
modeling. Its grouped bars show nominal precision, nominal coverage and
coverage with a common yaw error. Screening-only barely changes nominal
pilot precision: its $C_1$ is 56.68\%, versus Original's 56.64\%.
Its 3-m coverage nevertheless falls from 84.70\% nominally to 69.02\%
under common $+1^\circ$ error. Ignoring views without compatible detections
does not by itself account for an orientation error that recurs across images.
Figure~\ref{fig:calibration10}(a) then displays the precision--robustness
tradeoff directly: moving toward better coverage under misalignment can reduce
nominal fine precision. Marginal reaches 80.35\% 3-m coverage under yaw error
versus Original's 68.36\%, but its nominal $C_1$ falls to 52.65\%.
Yaw uncertainty modeling therefore explains most of the protection and
nominal precision cost.

Figure~\ref{fig:calibration10}(b) isolates what persistence adds beyond
Marginal across the six camera calibration conditions. Under common $+1^\circ$ error
in the pilot, its $C_1$ advantage is 2.70 percentage points. The sign
depends on the error pattern, however: camera-specific error reverses the
development gain to $-1.71$ points. Figure~\ref{fig:calibration10}(c)
provides the corresponding useful-coverage comparison. Its pilot
$+1^\circ$ interval spans $[-1.27,3.72]$ points, and all six
Persistent-minus-Marginal $C_3$ intervals per cohort include zero. The
observed benefit of retaining persistent dependence is therefore clearer
at the fine-precision threshold than at 3~m, favoring applications that
value the additional precision.

\subsection{Reporting and Processing Limits}
\label{sec:reporting10}
\begin{figure*}[tp]\centering
\includegraphics[width=.97\textwidth]{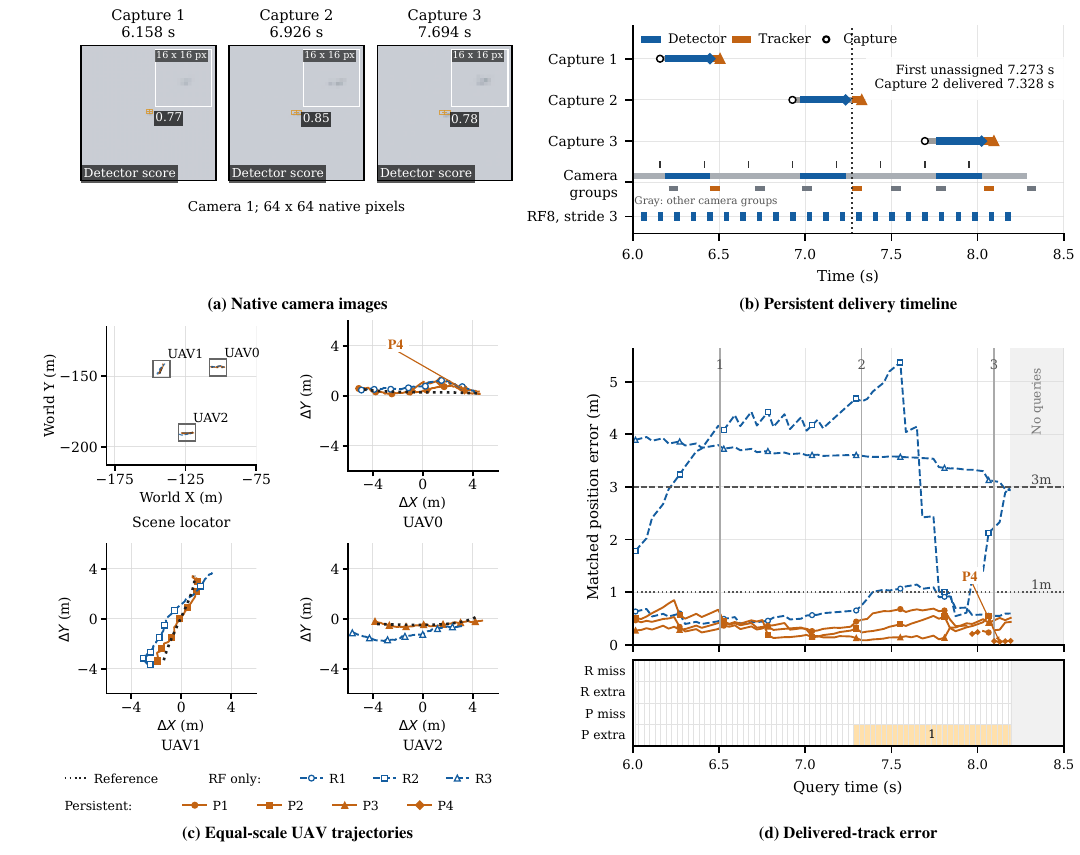}
\caption{Posthoc delivered-track example. (a) Native 64-pixel crops from three
nonconsecutive captures, with detector scores. (b) RF8 at stride 3 and
overlapping camera processing; the first unassigned report precedes
Capture 2's delivery. (c) Scene locator and three equal-scale
$12\times12$-m UAV trajectory windows. R1--R3 identify RF-only tracks;
P1--P4 identify Persistent tracks, not UAV numbers. (d) Position errors
under exclusive 30-m matching. R miss/P miss count unmatched reference
UAVs for RF-only/Persistent; R extra/P extra count their unassigned
output tracks.}
\label{fig:delivered-episode29}
\end{figure*}

\subsubsection{Shorter Unassigned Events, More Affected Missions}
Better localization does not guarantee cleaner reporting. In
Table~\ref{tab:resource10}, Persistent reduces pilot $E_3$ from same-budget
RF's 21.69 to 10.72 unassigned track-seconds per minute, yet $F/U$ rises
from $2/2$ to $3/3$ missions. Shorter events coexist with an event in an
additional mission, so that comparison fails the joint reporting criteria.
The additional event involves nearby competing identities with recent RF
information and confirmation, rather than a distant geometric outlier.

Figure~\ref{fig:delivered-episode29} connects this reporting issue to the
native observations and delivered tracks. Panel~(a) shows small UAV
signatures in original-pixel crops, with detector scores between 0.77 and
0.85. These detector scores are not track-association probabilities.
Panel~(b) separates capture, detector processing and tracker
delivery. The first unassigned report appears at approximately 7.273~s,
before Capture~2's update is delivered at 7.328~s. That image therefore
cannot explain the event's onset.

Figure~\ref{fig:delivered-episode29}(c) compares spatial behavior using
the same local scale for all three UAVs. The Persistent paths lie closer
to the reference paths, while the RF-only paths show larger deviations.
Panel~(d) shows the resulting delivered errors: an RF-only curve exceeds
5~m while the Persistent curves are mostly below the 1-m guide. The count
strips reveal what these matched-error curves alone omit. In particular,
the Persistent extra-track strip is active even when its assigned errors
are small. Accurate locations can therefore coexist with excess
identities. Together, these views point to an identity-management issue
without identifying the tracks' physical sources.

\begin{table*}[t]\centering\footnotesize
\caption{Nominal Munich controls. Coverage, GOSPA, ID/Frag and $E_3$ use 12
occupied missions (two per cell); $F/U$ and service use all 16.}
\label{tab:transfer-nominal25}\setlength{\tabcolsep}{3pt}
\begin{tabular}{@{}lrrrrrrrrr@{}}\toprule
Method & RF/mission & $C_1$(\%) & $C_3$(\%) & GOSPA(m) & ID/Frag & $E_3$ & $F/U$ & Tracker(s) & CAM(s)\\\midrule
RF stride 3 & 688 & 40.92 & 69.61 & 2.561 & 11/27 & 22.03 & 1/4 & 19.03 & 0.00\\
RF stride 1 & 2048 & 39.36 & 69.47 & 2.563 & 8/24 & 21.33 & 1/4 & 61.78 & 0.00\\
Original & 688 & 61.57 & 75.86 & 2.034 & 0/25 & 11.37 & 2/3 & 33.60 & 132.83\\
Marginal & 688 & 54.05 & 76.42 & 2.172 & 0/31 & 12.21 & 2/3 & 34.99 & 132.83\\
Persistent & 688 & 54.27 & 76.42 & 2.168 & 0/31 & 11.93 & 2/3 & 34.79 & 132.83\\
\bottomrule\end{tabular}\end{table*}

The reporting conclusion also depends on the RF baseline. Against dense
RF, Table~\ref{tab:resource10} instead shows fewer pilot missions with
any unassigned delivery: three for Persistent versus five for RF.

\subsubsection{Processing Delay and Service Cost}
Figure~\ref{fig:delivered-episode29}(b) distinguishes camera activity from
delivered updates: newer requests can replace queued updates. The RF saving has a
processing cost: Table~\ref{tab:resource10} reports 199.99~s of camera
service across the pilot. Nor does a simpler filter representation
guarantee lower measured service. Marginal uses 59.27~s of tracker service
versus Persistent's 58.96~s, so its simpler uncertainty model does not
produce a measured processing saving in this comparison.

\subsection{Descriptive Transfer to Munich}
\label{sec:transfer-results10}
Munich tests transfer to new geometry and roof-mounted sensor sites,
retaining the SFO detector, models, thresholds, prior, camera calibration
and acquisition settings in Table~\ref{tab:physical_setup}.
Table~\ref{tab:transfer-nominal25} reports the nominal outcomes.
Scene-specific receiver training is charged separately. Geometry and
observation generation change together.

Table~\ref{tab:transfer-nominal25} shows how the wireless resource tradeoff carries into the new
scene. Camera-assisted methods use 688 operational PRS occasions per
mission, compared with dense RF's 2,048, while adding 132.83~s of camera
service across the cohort. Camera processing thus complements a sparser
RF acquisition schedule. The tracker and camera columns separate these
processing requirements from the acquired wireless observations.

Average coverage favors camera assistance, but the transfer gain remains
uncertain. Table~\ref{tab:transfer-nominal25} gives a 6.94-percentage-point
$C_3$ gain for Persistent over dense RF, with primary Welch 95\% interval
$[-4.17,18.06]$, despite a positive bootstrap sensitivity interval
$[4.47,9.42]$. With only two missions per cell, one high-variance cell
dominates the Welch uncertainty. Resampling can only reuse the observed
missions, while Welch also reflects uncertainty in their within-cell
variation. The result is encouraging on average but does not establish a
transfer gain.

The other metrics reinforce the need to judge the delivered service as a
whole. GOSPA falls from dense RF's 2.563~m to 2.168~m for Persistent,
and unassigned-output duration also decreases. These improvements in set
quality coexist with interrupted tracks: Persistent has no identity
switches, yet Table~\ref{tab:transfer-nominal25} records more
fragmentations than dense RF, 31 versus 24. Reporting changes in opposing
directions: $F/U$ is $2/3$ versus RF's $1/4$, so fewer missions have any
unassigned delivery, but more have a track that is unassigned at its first
delivered report.
This comparison consequently fails the joint descriptive criteria
despite its favorable average coverage.

Munich also repeats the nominal precision cost: Persistent's $C_1$ is
54.27\% versus Original's 61.57\% in
Table~\ref{tab:transfer-nominal25}. Nominal $C_3$ is the same 76.42\% for
Marginal and Persistent. The pointwise Persistent-minus-Marginal
$C_3$ intervals under nominal and common $\pm1^\circ$ error include zero.
Thus the new scene also provides no established coverage advantage from
persistence.

The Munich pilot offers an encouraging second-scene example of camera
assistance supporting a sparse RF acquisition schedule. Its improvements
in observed average coverage and set quality, together with the recurring
calibration tradeoff, provide useful guidance for multimodal tracking design.

\section{Conclusion and Future Work}\label{sec:conclusion}
This paper studied the RF acquisition--tracking tradeoff and calibration
modeling in camera-assisted UAV tracking. In the shared-scene SFO experiment,
camera assistance improves 3-m coverage with fewer RF acquisitions while
adding processing cost. Independent uncertainty inflation captures most
observed yaw-error protection; Persistent adds selective fine-precision gains
over Marginal. Calibration handling costs nominal precision relative to
Original. Reporting needs separate attention: shorter unassigned events can
affect more missions.

Future multimodal ISAC systems should jointly adapt acquisition, processing
and information exchange to application needs. Distributed calibration,
interpretable uncertainty and validation across diverse environments should
support this integration, linking sensor models to wireless resource use
and application value.

\bibliographystyle{IEEEtran}
\bibliography{references}

\end{document}